\documentclass{IEEElmag}

\usepackage[authoryear,square]{natbib}
\setcitestyle{aysep={},citesep={,}}
\usepackage[colorlinks,urlcolor=blue,linkcolor=blue,citecolor=blue]{hyperref}
\makeatletter
\renewcommand{\NAT@nmfmt}[1]{\textcolor{black}{#1}}
\makeatother

\AtBeginDocument{\let\cite\citep}

\usepackage[hyphenbreaks]{breakurl}

\usepackage{color,array}
\usepackage{amsmath}
\usepackage{graphicx}

\begin{document}

\sptitle{Biomagnetics}

\title{Automated analysis of nanoparticle heating performance: application of the \textit{SLPcalculator} tool to the \textit{RADIOMAG} interlaboratory data}

\author{Iago López-Vázquez\affilmark{1}*}
\author{David Serantes\affilmark{1}}
\author{Òscar Iglesias\affilmark{2}}
\author{~Luc\'ia Guti\'errez\affilmark{3}}

\affil{Departamento de Física Aplicada, Instituto de Materiais (iMATUS), Universidade de Santiago de Compostela, 15782 Santiago de Compostela, Spain}

\affil{Departament de Física de la Matèria Condensada, Universitat de Barcelona and IN2UB, c/ Martí i Franquès 1, 08028 Barcelona, Spain}

\affil{Instituto de Nanociencia y Materiales de Aragón (INMA), CSIC-Universidad de Zaragoza, and CIBER-BBN, Spain}

\corresp{*Corresponding author: Iago López-Vázquez (iago.lopez@usc.es).}


\begin{abstract}
In this work, we apply the heating-performance tool \textcolor{blue}{SLPcalculator} to analyze the interlaboratory data reported by the RADIOMAG consortium. Our results, based on the \textit{Peak Analysis Method} (PAM), show a dispersion of the heat production values significantly smaller than those based on the \textit{Corrected Slope Method} (CSM) used in the original RADIOMAG analysis: the standard deviation ($\sigma$) of the heating values obtained \textit{via} the PAM analysis is $\sigma\sim 16.0~\mathrm{W\,g^{-1}}$, against $\sigma\sim 24.0~\mathrm{W\,g^{-1}}$ for the CSM (on average). The lower dispersion observed across the RADIOMAG measurements suggests that PAM may yield heating-performance estimates that are less sensitive to variations in experimental conditions. Moreover, \textcolor{blue}{SLPcalculator} automates the selection of fitting intervals, reducing the risk of human error associated with manual fitting and allowing the RADIOMAG curves considered here to be analyzed consistently in about one hour.
\end{abstract}

\begin{IEEEkeywords}
Biomagnetics, calorimetry, magnetic hyperthermia, magnetic nanoparticles, specific loss power
\end{IEEEkeywords}

\maketitle

\section{INTRODUCTION}

Magnetic nanoparticles (MNPs) may release heat when subjected to a remote alternating (AC) magnetic field, what motivated intense research activity for cancer treatment through magnetic hyperthermia (MH) ~\cite{soetaert2020cancer,brahiti2026magnetic}. More recently, the interest of MH has also expanded to non-oncological applications ~\cite{gavilan2025magnetic}.

A key parameter to characterize MNPs in the frame of MH is the \textit{Specific Loss Power} (SLP), which quantifies the heating capability of the particles when exposed to the AC magnetic field. Two main approaches are used to determine SLP: magnetometry~\cite{garaio2014wide}, which directly determines magnetic losses, and calorimetry~\cite{andreu2013accuracy}, which infers them from the temperature evolution of a MNP colloid over time. For a more detailed comparison of both techniques, see Refs.~\cite{garaio2014wide,guibert2017magnetic,wells2022multi}. Although calorimetry is the most widely used technique for SLP determination, its implementation is not straightforward, and accurate SLP determination remains challenging.

SLP is measured in ensembles of nanoparticles that are typically size- and shape-polydisperse, leading to a distribution of heating efficiencies~\cite{ccam2026tuning}. Moreover, interparticle interactions may modify the collective magnetic response~\cite{conde2015single}. In addition, under certain conditions, these systems may go through slow structural rearrangements such as chain formation~\cite{saville2014formation,morales2021time}. As a result, we may be characterizing inherently dynamic complex systems.

Equally important is the role of the embedding medium and the experimental setup. Even if the previous effects associated with interactions and time-dependent restructuring are suppressed, for example by immobilizing the particles in a resin~\cite{fernandez2024reversible}, the thermal properties of the surrounding medium still have a critical influence on the measured SLP. The medium acts simultaneously as a heat sink and a heat conductor, with the heat generated by the nanoparticles being continuously transferred to and dissipated through the environment. Consequently, the measured temperature evolution depends not only on the nanoparticles themselves, but also on the thermal capacity, thermal conductivity, and dimensions of the system, as well as on the thermal boundary conditions. A typical approach in MH experiments is to seek quasi-adiabatic conditions~\cite{chalkidou2011vitro}, allowing SLP to be estimated from the initial temperature rise. However, this turns out to be less straightforward than often assumed~\cite{landi2013simple}. In any case, what is ultimately measured are not the heating properties of the nanoparticles alone, but those of the complete system, namely the nanoparticles together with their environment.

As a result of all these effects on the SLP determination, large variability on the results, arising from differences in experimental setups, measurement protocols, and data analysis procedures has been detected ~\cite{andreu2013accuracy}. Indeed, even measurements performed on comparable samples under similar excitation conditions may yield substantially different SLP values~\cite{soetaert2017experimental,ruta2024beyond}. This variability highlights the need for objective and reproducible fitting procedures~\cite{ring2020impact}. Such challenges motivated the European project RADIOMAG, specifically devoted to addressing issues of standardization, traceability, and interlaboratory reproducibility in magnetic nanoparticle characterization~\cite{ludwig2013characterization}. The resulting RADIOMAG interlaboratory dataset, comprising heating curves measured by different laboratories, provides an excellent benchmark for evaluating SLP determination methodologies~\cite{wells_2020_4281154, wells2021challenges}. 

In this work, we analyze the RADIOMAG heating curves using the
\textit{Peak Analysis Method} (PAM)~\cite{ruta2024beyond} as
implemented in SLPcalculator~\cite{lopez2026slpcalculator}.
In this tool, we combine PAM, which estimates SLP from two linear
fits on either side of the temperature peak near field switch-off,
with an automated $F$-test to select the linear fitting range,
as described in Section~\ref{sec:SLPcalculator}.
We compare the resulting SLP values with those originally obtained
using the \textit{Corrected Slope Method} (CSM)~\cite{Wildeboer_2014}.
The comparison includes only curves for which the PAM fitting
range satisfies the $F$-test criterion
(Section~\ref{sec:SLPcalculator}).
For this common subset of measurements,
we quantify the dispersion of the SLP estimates from each method
using the sample standard deviation and the coefficient of
variation. Our aim is to assess the practical utility of
SLPcalculator and determine whether PAM yields more consistent
SLP estimates across measurements. For a detailed analysis of the
instrumental limitations relevant to interpreting these results,
a recent discussion has been provided by Hanson \textit{et al.}~\cite{hanson2026unravelling}.

The work is organized as follows: Section~\ref{sec:SLPcalculator} describes the method and its
implementation. Section~\ref{sec:results} first compares the
SLP values obtained for individual measurements and then
examines their distributions and dispersion using violin
plots and statistical indicators. Finally, Section~\ref{sec:conclusions} summarizes the main
findings.

\section{SLPcalculator: method and implementation}
\label{sec:SLPcalculator}

SLPcalculator estimates the SLP of magnetic nanoparticles from
experimental temperature curves. It combines PAM with an
automated $F$-test to identify the linear fitting
range~\cite{lopez2026slpcalculator}. We used the freely
available web interface at \url{https://slpcalculator.com}
to analyze the RADIOMAG temperature curves. For the comparison
with the original CSM results, we retained only measurements
for which the PAM fitting range satisfied the $F$-test criterion.

The PAM is based on the heat diffusion equation
\begin{equation}
    \rho_r c_r \frac{\partial \Delta T_r}{\partial t}
    =
    k_r \frac{\partial^2 \Delta T_r}{\partial r^2}
    + S_0,
    \label{eq:heat_diffusion}
\end{equation}
where $\Delta T_r=T_r-T_{\mathrm{env}}$, $\rho_r$ is the density,
$c_r$ is the specific heat capacity, $k_r$ is the thermal
conductivity, and $S_0$ is the heat source term. The subscript $r$ indicates spatial
dependence, and $\mathrm{env}$ denotes the environment.

Without loss of generality, the heating and cooling branches of
Eq.~\eqref{eq:heat_diffusion} can be written as
\begin{align}
    \left[\frac{\partial \Delta T_r}{\partial t}\right]_{\mathrm{heating}}
    &=
    \alpha_r
    \left[\frac{\partial^2 \Delta T_r}{\partial r^2}\right]_{\mathrm{heating}}
    + S,
    \label{eq:heating}
    \\
    \left[\frac{\partial \Delta T_r}{\partial t}\right]_{\mathrm{cooling}}
    &=
    \alpha_r
    \left[\frac{\partial^2 \Delta T_r}{\partial r^2}\right]_{\mathrm{cooling}},
    \label{eq:cooling}
\end{align}
where $\alpha_r=k_r/(\rho_r c_r)$ and $S=S_0/(\rho_r c_r)$.

\begin{figure}[!t]
    \centering
    \includegraphics[width=\columnwidth]{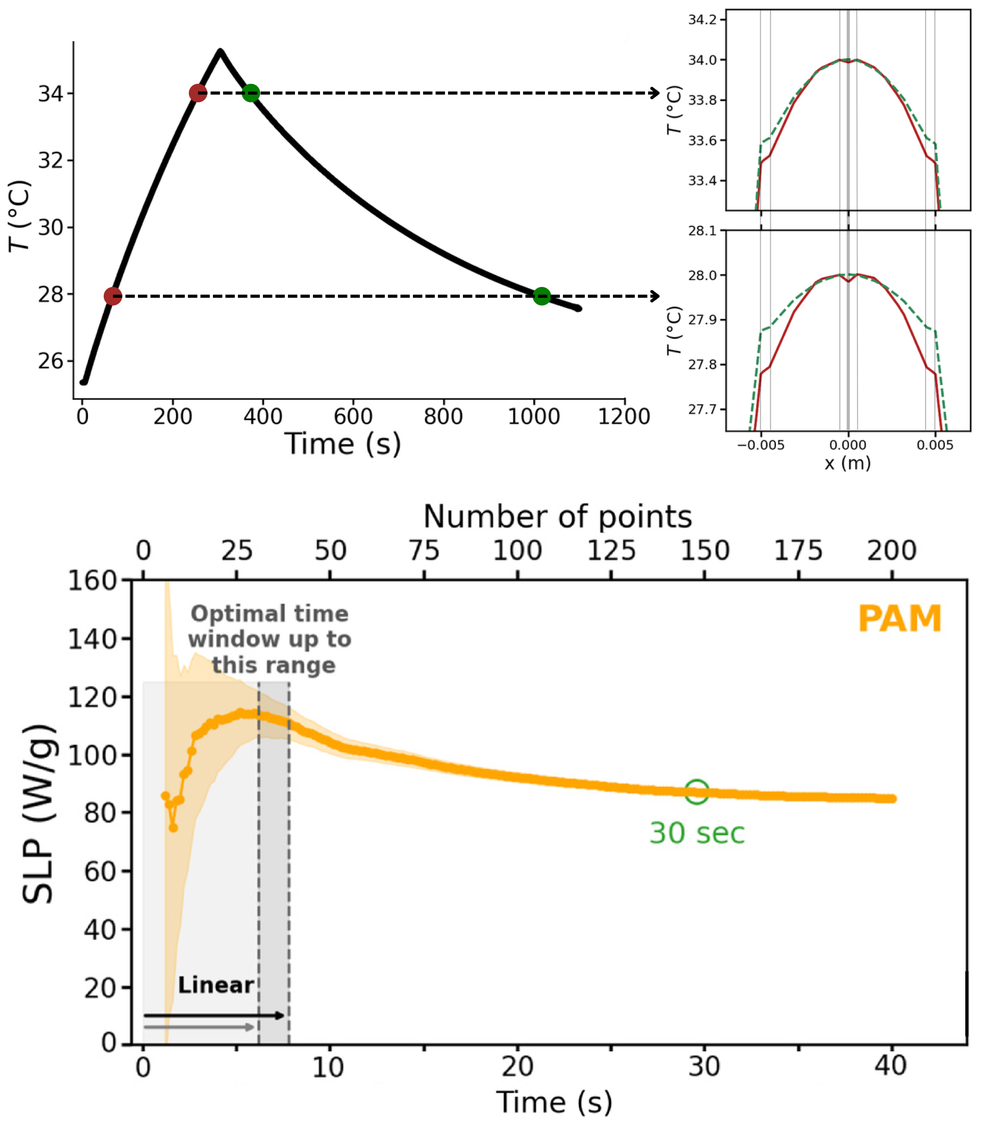}
    \caption{Physical basis of PAM and selection of the linear fitting
range. The upper panel shows the temperature evolution and spatial
profiles obtained from COMSOL simulations. Profiles on the heating
and cooling branches are compared at matched probe temperatures
and agree more closely near the peak. The lower panel shows the
PAM estimate of SLP as a function of the number of fitted points.
The shaded vertical band marks the range of fitting windows selected
by the $F$-test. The upper and lower panels are adapted from
Figs.~5(b) and~2(a), respectively, of Ref.~\cite{lopez2026slpcalculator},
with permission from the Royal Society of Chemistry.}
    \label{fig:method}
\end{figure}

The upper panel of Fig.~\ref{fig:method}, adapted from Fig.~5(b)
of Ref.~\cite{lopez2026slpcalculator}, uses COMSOL simulations
to illustrate how the spatial temperature profiles evolve near
the peak. The profiles on the heating and cooling branches are
compared at matched temperatures at the probe position. Their
agreement improves as the peak is approached, motivating the
PAM assumption that the spatial diffusion terms immediately
before and after field switch-off approach the same value.
Subtracting Eqs.~\eqref{eq:heating} and \eqref{eq:cooling}
in this limit cancels these terms and gives
\begin{equation}
    S =
    \left[\frac{\partial \Delta T_r}{\partial t}\right]_{\mathrm{heating}}
    -
    \left[\frac{\partial \Delta T_r}{\partial t}\right]_{\mathrm{cooling}}.
    \label{eq:pam_S}
\end{equation}
The slope difference $S$ is converted to SLP through
\begin{equation}
    \mathrm{SLP}
    =
    S \cdot
    \frac{
        \left(\frac{\rho_{\mathrm{NP}}}{C}-1\right)\rho_w c_w
        + \rho_{\mathrm{NP}}c_{\mathrm{NP}}
    }{\rho_{\mathrm{NP}}},
    \label{eq:pam_SLP}
\end{equation}
where $C$ is the iron oxide mass concentration and the subscripts
$\mathrm{NP}$ and $w$ denote the nanoparticles and water,
respectively.

In practice, the slopes in Eq.~\eqref{eq:pam_S} are estimated
by linear fits immediately before and after the peak. As illustrated by the example in the lower panel of Fig.~\ref{fig:method}, the estimated SLP varies with the number of points included in the fits. To identify
the range over which a linear fit is adequate, SLPcalculator
compares linear and quadratic fits for each window using
\begin{equation}
    F_x =
    \frac{\chi^2(m)-\chi^2(m+1)}
         {\chi^2(m+1)/(N-m-1)},
    \label{eq:F_test}
\end{equation}
where $N$ is the number of temperature points in the fitting
window. The quantities $\chi^2(m)$ and $\chi^2(m+1)$ are the
residual chi-square statistics for the linear and quadratic
fits, respectively, evaluated on the same $N$ points. The
linear fit has $m=2$ free parameters, the slope and intercept,
and the quadratic fit adds the coefficient of the $t^2$ term. A fitting window satisfies
the criterion when $F_x<F_{\mathrm{crit}}$, with $F_{\mathrm{crit}}$
evaluated at a significance level of $\alpha=0.05$. The shaded
band in the lower panel highlights the selected range of windows.

\section{Results and discussion} \label{sec:results}

\subsection{Comparison of SLP values for individual measurements}

We compare the SLP values reported in the RADIOMAG study,
obtained using the CSM, with those calculated
from the original experimental temperature curves using the PAM
implemented in SLPcalculator. As stated before, this comparison includes only measurements satisfying the F-Test acceptance criteria, ensuring that both methods are evaluated using the same subset of curves.

For each sample, the iron oxide concentration and thermal
properties used in SLPcalculator were the same in both rounds.
The iron oxide concentrations were $40.6~\mathrm{mg\,mL^{-1}}$
for Sample~1 (maghemite, $\gamma\text{-}\mathrm{Fe_2O_3}$)
and $3.9~\mathrm{mg\,mL^{-1}}$ for Sample~2 (magnetite, $\mathrm{Fe_3O_4}$). Across the measurements included
in the PAM--CSM comparison, the magnetic field amplitude
$H_{\max}$ ranged from $6.18$ to $15.00~\mathrm{kA\,m^{-1}}$
and the frequency $f$ from $194$ to $928~\mathrm{kHz}$.
The concentrations and excitation conditions were taken from
the RADIOMAG dataset~\cite{wells_2020_4281154}.

\begin{figure}[!t]
    \centering
    \includegraphics[width=\columnwidth]{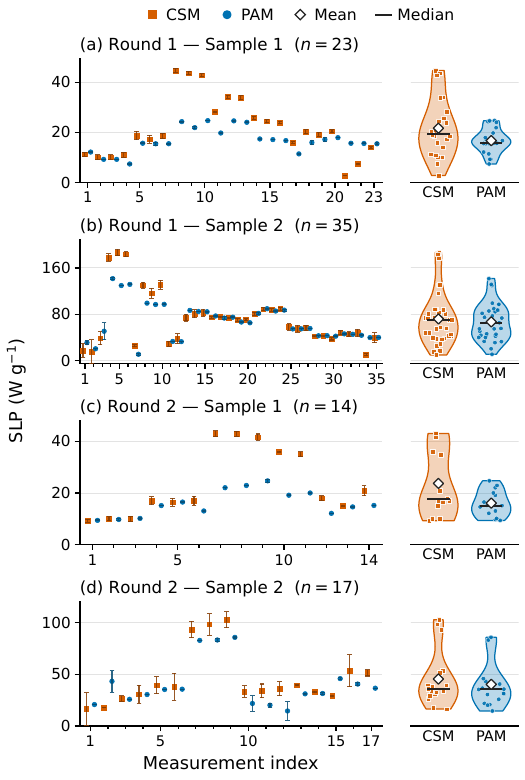}
    \caption{Comparison of SLP estimates obtained using CSM
        (orange squares) and PAM (blue circles). Each row
        corresponds to one round--sample group, and $n$ denotes
        the number of paired measurements. The left-hand panels
        show the paired estimates, ordered by laboratory and
        repetition. Error bars show the uncertainties associated
        with the individual estimates, with some bars smaller
        than the corresponding markers. The right-hand panels
        show violin plots of the same estimates, using the same
        vertical scale within each row. Points within the violins
        represent individual estimates, white diamonds indicate
        arithmetic means, and black horizontal lines indicate
        medians.}
    \label{fig:comparison_4}
\end{figure}

The left-hand panels of Fig.~\ref{fig:comparison_4} compare
the CSM and PAM estimates for individual measurements in all
four round--sample groups. The paired CSM and PAM estimates
and their associated uncertainties are available in
Zenodo~\cite{radiomag_slp_pam_csm}. The two methods yield SLP values
of comparable magnitude, with the degree of agreement varying
from one measurement to another. For example, panel~(a) shows that for Sample~1 in Round~1, the mean SLP is
$21.7~\mathrm{W\,g^{-1}}$ for CSM and
$16.7~\mathrm{W\,g^{-1}}$ for PAM, and the PAM estimates
show a narrower spread.

\subsection{Distribution and dispersion of SLP values}

The right-hand panels of Fig.~\ref{fig:comparison_4} show
violin plots of the SLP estimates obtained with CSM and PAM
for the four combinations of measurement round and sample.
Within each group, both distributions are based on the same
measurements, selected using the PAM $F$-test criterion.
In all four groups, both the mean (white diamond)
and the median (black horizontal line) are lower for PAM
than for CSM. The PAM estimates also span a narrower range
of SLP values. This difference is particularly apparent for
Sample~1 in both rounds. In panels~(a) and~(c), several of
the highest CSM estimates visible on the left extend above
the range of the PAM estimates, giving the orange violins
a longer upper tail in each case.

We quantify the spread seen in the violin plots using the sample
standard deviation $\sigma$. For each method and group, $\sigma$
is calculated from the $n$ SLP estimates using $n-1$ degrees of
freedom. To express the spread relative to the mean SLP, we use
the coefficient of variation~\cite{nist_cv},
\begin{equation}
    CV = \frac{\sigma}{\overline{\mathrm{SLP}}}\times 100,
    \label{eq:CV}
\end{equation}
where $\overline{\mathrm{SLP}}$ is the arithmetic mean for the
corresponding method and group.

We express the reductions in $\sigma$ and $CV$ with PAM relative
to CSM as percentages,
\begin{align}
    R_{\sigma} &=
    \left(1-\frac{\sigma_{\mathrm{PAM}}}
                   {\sigma_{\mathrm{CSM}}}\right)\times 100,
    \label{eq:Rsigma}\\
    R_{CV} &=
    \left(1-\frac{CV_{\mathrm{PAM}}}
                   {CV_{\mathrm{CSM}}}\right)\times 100.
    \label{eq:RCV}
\end{align}
Positive values of $R_{\sigma}$ and $R_{CV}$ indicate lower
absolute and relative dispersion with PAM, respectively.

\begin{figure}[!t]
    \centering
    \includegraphics[width=\columnwidth]{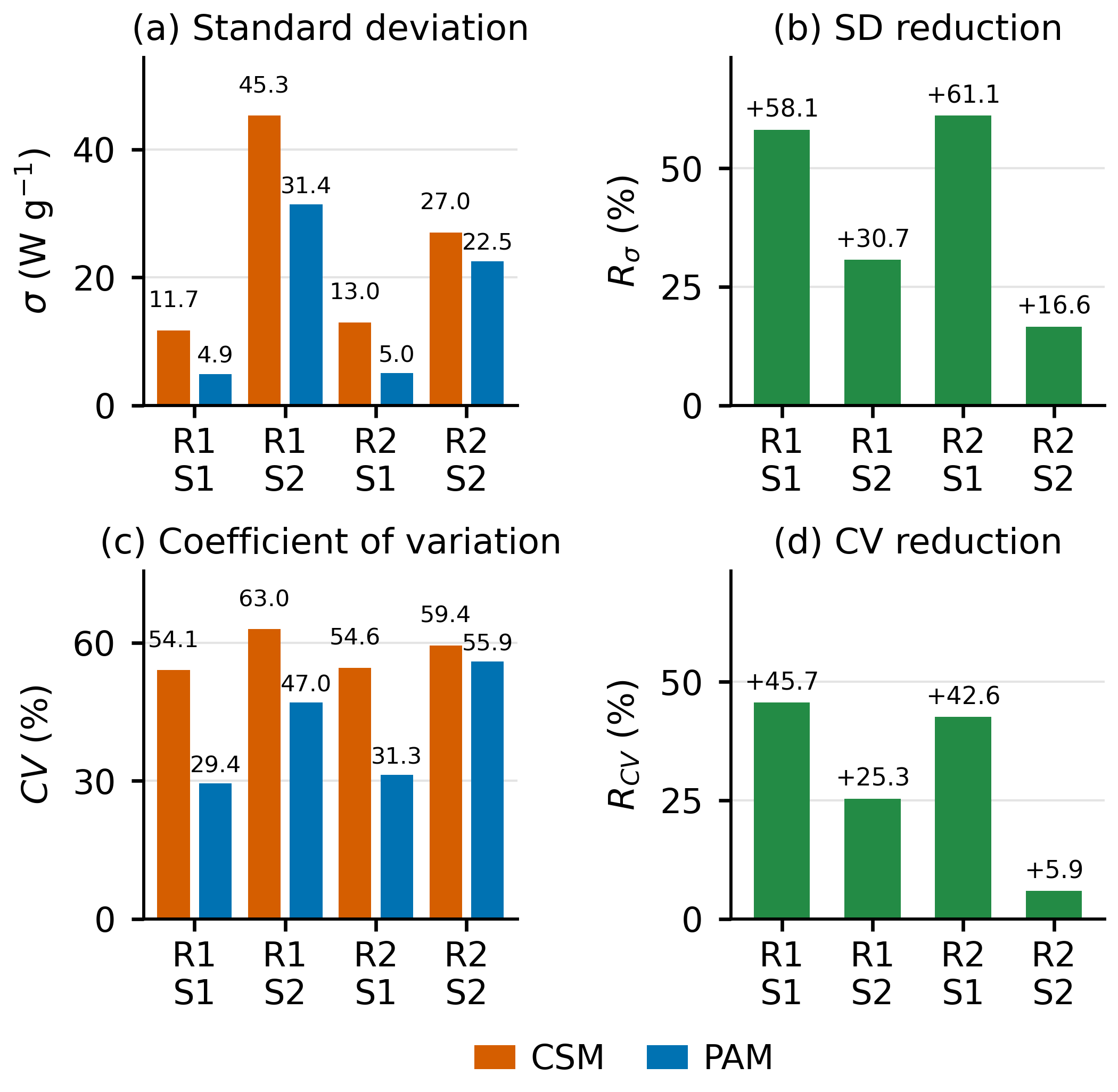}
    \caption{
        Dispersion of the CSM and PAM SLP estimates. Panels (a) and (b)
        show the sample standard deviation $\sigma$ and its relative
        reduction $R_{\sigma}$. Panels (c) and (d) show the coefficient
        of variation $CV$ and its relative reduction $R_{CV}$. Both
        reductions are expressed relative to CSM. R1 and R2 denote the
        measurement rounds, and S1 and S2 denote the samples.
    }
    \label{fig:dispersion}
\end{figure}

Panels (a) and (b) of Fig.~\ref{fig:dispersion} show that PAM yields a
lower standard deviation in all four datasets. For Sample~1,
$\sigma$ decreases from $11.7$ to $4.9~\mathrm{W\,g^{-1}}$ in
Round~1 and from $13.0$ to $5.0~\mathrm{W\,g^{-1}}$ in Round~2,
corresponding to relative reductions of $58.1\%$ and $61.1\%$.
For Sample~2, the reductions in $\sigma$ are $30.7\%$ and
$16.6\%$ in Rounds~1 and~2, respectively. 

PAM also yields a lower coefficient of variation in all four
datasets, as shown in panels (c) and (d) of Fig.~\ref{fig:dispersion}.
For Sample~1, the $CV$ decreases from $54.1\%$ to $29.4\%$ in
Round~1 and from $54.6\%$ to $31.3\%$ in Round~2, giving relative
reductions of $45.7\%$ and $42.6\%$. For Sample~2, the $CV$
decreases from $63.0\%$ to $47.0\%$ in Round~1 and from $59.4\%$
to $55.9\%$ in Round~2, giving reductions of $25.3\%$ and $5.9\%$.
The reductions in both $\sigma$ and $CV$ indicate that the PAM
estimates are more consistent across the paired measurements in
each group, with lower dispersion in absolute terms and relative
to the mean.

In addition to the reduction in dispersion and the improvement
in the consistency of the SLP estimates, another relevant
advantage of this methodology is related to the time needed to
analyze the data. Indeed, the time required for the analysis of
the RADIOMAG curves considered in this study was approximately
one hour. This included the automated selection of fitting
intervals and the calculation of SLP values. The automated
procedure also reduces the possibility of human error associated
with manual fitting of the curves. These features make
SLPcalculator well suited to the rapid and consistent analysis
of large interlaboratory datasets.

\section{Conclusions} \label{sec:conclusions}

In this work, we applied SLPcalculator to the automated analysis
of experimental temperature curves from the RADIOMAG
interlaboratory study. We compared the SLP values obtained
using the \textit{Peak Analysis Method} (PAM) with those originally reported using the \textit{Corrected Slope Method} (CSM), considering the same subset of measurements satisfying the F-Test acceptance criteria.

The two methods yielded comparable median SLP values across
the four round--sample groups. CSM gave higher mean SLP values
in each group, with the difference between the two means smaller
than the corresponding CSM standard deviation. PAM yielded lower
standard deviations and coefficients of variation in all four
groups. Averaged across the groups, the standard deviation
decreased from approximately $24.0~\mathrm{W\,g^{-1}}$ for CSM
to $16.0~\mathrm{W\,g^{-1}}$ for PAM.

Applying PAM through SLPcalculator also made the analysis
straightforward. The full web-based analysis of the RADIOMAG
curves considered in this study took approximately one hour,
demonstrating the practical utility of the tool for the rapid
analysis of experimental datasets. By automatically selecting
the fitting intervals for each curve, SLPcalculator applies the
same criterion across the dataset and reduces the manual work
involved in analyzing individual curves.

Although the present study focuses on magnetic heating,
the PAM formulation is not restricted to a particular
energy source and can also be applied to photothermal
heating characterization. A comparable interlaboratory
dataset for photothermal heating would enable a similar
assessment of analysis methods and their influence on
the dispersion of the results. Establishing such a
dataset would therefore be valuable for the community.

\begin{ack}
This work was supported by the Spanish Ministry of Science, Innovation and Universities (MICIU) and the State Research Agency (AEI, 10.13039/501100011033) through Grants No. PID2024-157172NB-I00, No. PID2025-171111OB-I00, No. CNS2023-144321, and through a Ramón y Cajal Fellowship (No. RYC2020-029822-I) to D.S. The Severo Ochoa Centres of Excellence program through Grant CEX2023-001286-S funded by MICIU/AEI/10.13039/501100011033 is also acknowledged. Additional funding was provided by the Generalitat de Catalunya
under Grant No.~2025SGR00619 and by the Xunta de Galicia under
Grant Nos.~ED431F 2022/005 and ED431B 2023/055. The authors would like to acknowledge Fondo Social del Gobierno de Aragón (grupo DGA E54\_26R).
\end{ack}

\bibliographystyle{MagneticsLetters}
\bibliography{sample}

\end{document}